\PassOptionsToPackage{hypertexnames=false}{hyperref}
\documentclass[fleqn,usenatbib]{mnras}
\usepackage[T1]{fontenc}
\usepackage{amsmath,amssymb,graphicx,booktabs,xcolor}
\usepackage{mathptmx}
\hypersetup{colorlinks=true,linkcolor=blue,citecolor=blue,urlcolor=blue,pdftitle={MWC 656 and a putative tertiary},pdfauthor={P. Gandhi et al.}}

\newcommand{\gaia}{\textit{Gaia}}
\newcommand{\msun}{\mathrm{M}_{\odot}}
\newcommand{\kms}{km\,s$^{-1}$}
\newcommand{\masyr}{\mathrm{mas\,yr^{-1}}}

\newcommand{\Be}{\mathrm{Be}}
\newcommand{\ph}{\mathrm{ph}}

\def\mbe{$M_{\rm Be}$}

\def\mwc{MWC~656}

\title[MWC 656 in Gaia DR4]{The environment and nature of MWC 656 in {\em Gaia} DR4}
\newcommand{\orcidicon}[1]{\kern0.08em\href{https://orcid.org/#1}{\raisebox{0.3ex}{\includegraphics[height=1.02ex]{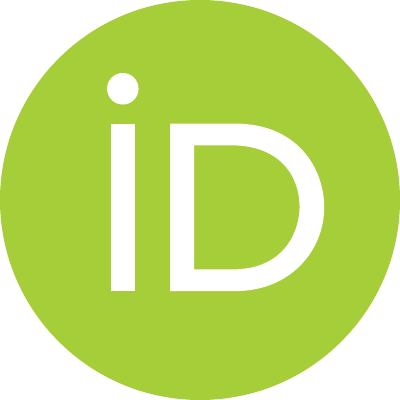}}}}
\author[P. Gandhi et al.]{P.~Gandhi\orcidicon{0000-0003-3105-2615}$^{1}$, C.~S.~Stalin\orcidicon{0000-0002-4998-1861}$^{2}$, S.~Muneer\orcidicon{0000-0002-4024-956X}$^{2}$, D.~Stern\orcidicon{0000-0003-2686-9241}$^{3}$, C.~Knigge\orcidicon{0000-0002-1116-2553}$^{1}$, Y.~Zhao\orcidicon{0000-0002-9547-8677}$^{1}$, K.~Burdge\orcidicon{0000-0002-7226-836X}$^{4}$, P.~Charles$^{1}$,
\newauthor J.~Casares\orcidicon{0000-0001-5031-0128}$^{5,6}$, I.~Negueruela\orcidicon{0000-0003-1952-3680}$^{7}$, T.~J.~Maccarone\orcidicon{0000-0003-0976-4755}$^{8}$, J.~M\"uller-Horn\orcidicon{0000-0001-9590-3170}$^{9,10}$, C.~Dashwood Brown\orcidicon{0009-0000-2064-3810}$^{1}$,
\newauthor J.~R.~G.~Thompson\orcidicon{0009-0008-9635-2196}$^{1}$, P.~Nuchvanichakul\orcidicon{0009-0008-7891-3092}$^{1}$\\
$^{1}$School of Physics and Astronomy, University of Southampton, Southampton SO17 1BJ, UK\\
$^{2}$Indian Institute of Astrophysics, Koramangala, Bengaluru 560034, India\\
$^{3}$Jet Propulsion Laboratory, California Institute of Technology, 4800 Oak Grove Drive, Pasadena, CA 91109, USA\\
$^{4}$Department of Physics \& Kavli Institute for Astrophysics and Space Research, Massachusetts Institute of Technology, Cambridge, MA 02139, USA\\
$^{5}$Instituto de Astrof\'isica de Canarias, E-38205 La Laguna, Tenerife, Spain\\
$^{6}$Departamento de Astrof\'isica, Universidad de La Laguna, E-38206 La Laguna, Tenerife, Spain\\
$^{7}$Departamento de F\'isica, Universidad de Alicante, E-03690 San Vicente del Raspeig, Alicante, Spain\\
$^{8}$Department of Physics \& Astronomy, Texas Tech University, Box 41051, Lubbock, TX 79409-1051, USA\\
$^{9}$Max-Planck-Institut f\"ur Astronomie, K\"onigstuhl 17, 69117 Heidelberg, Germany\\
$^{10}$Fakult\"at f\"ur Physik und Astronomie, Universit\"at Heidelberg, Im Neuenheimer Feld 226, 69120 Heidelberg, Germany
}
\date{First Received 2026 Dec 09.}
\pubyear{2026}
\begin{document}
\label{firstpage}
\pagerange{\pageref{firstpage}--\pageref{lastpage}}
\maketitle

\begin{abstract}
During an investigation of the nature of the X-ray--emitting post-interaction Be binary \mwc, we serendipitously identified a candidate tertiary star at an angular separation of $\approx$\,$18$\,arcsec with very similar parallax as well as proper-motion magnitude and direction. Spectroscopic follow-up classifies this as a likely A0V star with a spectroscopic distance and mean radial velocity compatible with \mwc. The catalogue parallaxes differ by $2.6\sigma$, but calibration against a sample of known visual binaries shows this tolerance to be within astrometric systematic uncertainties. Field densities give a chance-alignment probability of up to $9\times10^{-5}$ for a similarly bright astrometric match within 18~arcsec, and only two of 1002 displaced search positions yield an equally good match for fainter candidates. These facts together favour a physical association. At a common distance of 1.98~kpc, the projected separation is $3.5\times10^4$~au and the relative transverse speed is $0.49\pm0.05$~\kms\ (formal error). For the adopted mass and measured transverse speed, binding requires an absolute radial-velocity difference below 0.57~\kms, beyond the precision of current spectra. We find some evidence for a wide and sparse co-moving population around \mwc. For the inner binary, the 95~per cent upper limit on the photocentre orbit is 0.061~mas at the 59-d period, consistent with a stripped companion. In an alternative black-hole companion scenario, the predicted 0.120-mas orbit of the representative model exceeds the upper limit of the astrometric-orbit fits.
\end{abstract}

\section{Introduction}\label{sec:intro}

MWC~656 (HD~215227) was recognised as an emission-line star in the early spectroscopic surveys at Mount Wilson Observatory and included in the first supplement to the Mount Wilson Catalogue \citep{Merrill1943}. It was the first Galactic Be star proposed to host a black hole \citep{Casares2014}. The proposal was motivated by two emission-line velocity curves. Fe\,\textsc{ii}~$\lambda4583$ emission from the inner decretion disc was taken to trace the Be star, and He\,\textsc{ii}~$\lambda4686$ emission was attributed to an accretion disc around an unseen companion. The resulting mass ratio, $q=M_2/M_{\Be}=0.41\pm0.07$, combined with a Be-star mass of 10--16\,$\msun$\ from a B1.5--B2\,\textsc{iii} classification, implied a companion of 3.8--6.9\,$\msun$. Photospheric He\,\textsc{i}~$\lambda6678$ absorption later gave a Be-star velocity amplitude at least a factor of two smaller \citep{Rivinius2022}. Independent high-resolution spectroscopy yielded an orbital period $P=59.028$~d and placed the companion below about 2.4\,$\msun$\ for the adopted range of Be-star masses \citep{Janssens2023}. From 29 optical spectra, \citet{MuellerHorn2026} inferred $q=0.19^{+0.04}_{-0.03}$. Their ultraviolet spectra revealed a hot companion consistent with a stripped star. The source displays faint X-ray emission, originally attributed to accretion onto a black hole \citep{MunarAdrover2014}; but this may instead arise from shocks produced by the interaction of the stripped-star wind with the Be-star decretion disc \citep{MuellerHorn2026}.

The binary lies about 400~pc below the Galactic plane.  The evolutionary history of the source, the origin of its X-ray emission, and its environment, all remain to be fully understood, though it is no longer considered to be an X-ray binary hosting a dynamically confirmed compact object \citep{Nuchvanichakul2025}.

During an investigation of X-ray binaries in the lead up to \gaia\ Data Release~4 (DR4), we identified a star $17.8$~arcsec south-east of \mwc\ with a similar proper motion. Wide tertiaries are sensitive to any impulse received by the inner binary. In V404~Cyg, a companion at least 3500~au from the black-hole binary limits the natal kick to a few \kms\ \citep{Burdge2024}. If the neighbour of \mwc\ is a surviving tertiary, its present separation and relative velocity likewise constrain the outer orbits and recoils compatible with the binary's history of mass transfer.

Here, we present results from DR4 astrometry of the field, together with new spectroscopic follow-up of the candidate tertiary. The two companions are tested on different scales. For the wide candidate, we compare the distances and velocities of the two stars, test how often the field produces a similar neighbour, and determine the velocity difference that binding would allow. For the unresolved inner binary, the individual DR4 measurements trace the motion of the combined photocentre. A dark companion of several solar masses would produce a larger displacement than the proposed stripped star, whose own light further reduces the photocentre orbit. We briefly  discuss implications for mass transfer if the triple is gravitationally bound. In the appendices, we also present the results of a search of any larger-scale stellar association in the field, as well as a search for similar candidate companions to other Be stars. 

\section{DR4 astrometry and distance}\label{sec:data}

\begin{figure*}
\centering
\includegraphics[width=\textwidth]{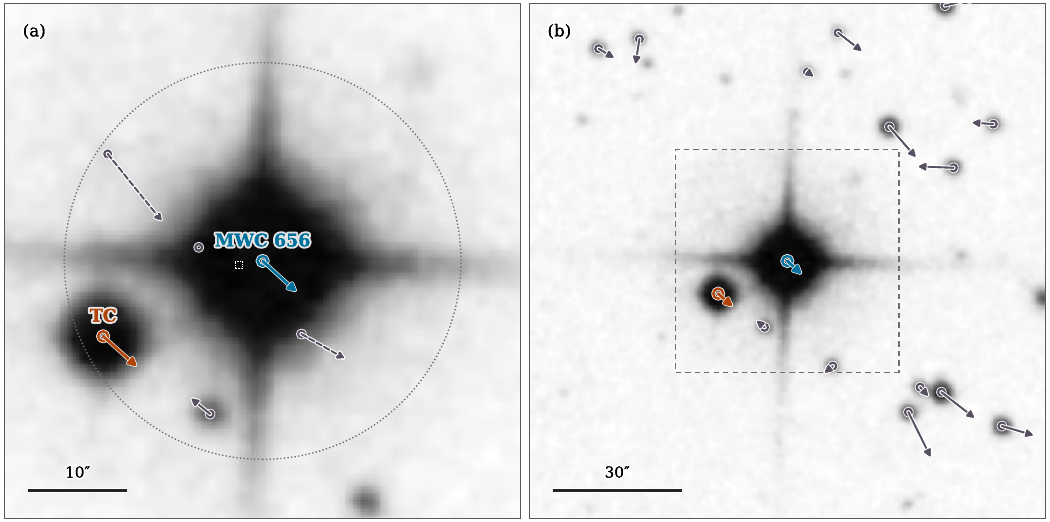}
\caption{MWC~656 and its tertiary candidate (TC) on the DSS2 red plate. North is up and east is left. {\bf (a)} DR4 sources within $20$~arcsec of the binary (large circle) are highlighted. The only exception is the single dashed square, representing the DR3 neighbour discussed in Appendix\,\ref{app:qc}. {\bf (b)} The surrounding $2\times2$~arcmin field, highlighting sources with $G\leq19$ and reliable DR4 proper motions. The dashed square encloses panel (a). Arrows show the displacement over 1000~yr at the DR4 proper motion. Blue and orange identify MWC~656 and TC. Dashed arrows denote unreliable astrometry.}
\label{fig:field}
\end{figure*}

Table~\ref{tab:astrometry} lists the primary \texttt{gaiadr4.gaia\_source} measurements \citep{Hernandez2026} of \mwc\ and the tertiary candidate (hereafter, TC), and Fig.\,\ref{fig:field} shows optical imaging of the field. TC is readily discernible as the brightest neighbour within 20~arcsec of \mwc. Both stars retained their DR3 identifiers and have unique probable DR4 matches. Their DR4 solutions have six parameters: a pseudocolour, the effective wavenumber inferred from colour-dependent image shifts \citep{Lindegren2021a}, is estimated together with the five astrometric parameters \citep{Hernandez2026,Lindegren2026}. Neither solution uses blended transits. The accepted along-scan measurements span 5.17~yr. Refitting the six parameters to these measurements, using the DR4 observation weights and a zero-centred Gaussian prior of width $0.085\,\mu{\rm m}^{-1}$ on the correction to the input effective wavenumber, reproduces both catalogue parallaxes to within $0.01\,\mu$as. A closer visual neighbour identified in DR3 (but no longer present in DR4) is discussed separately in Appendix~\ref{app:qc}.

\begin{table*}
\centering
\caption{Primary \gaia\ DR4 solutions for MWC~656 and the tertiary candidate (TC). Positions are ICRS at J2017.5. The corrected parallax is the raw value minus the catalogue \texttt{tentative\_parallax\_bias} \citep{Lindegren2026}. Quoted errors are formal $1\sigma$ uncertainties, except that the corrected parallax carries a second, systematic term of $7\,\mu$as for the bias correction (Section~\ref{sec:data}). The parallax-inversion distances combine the formal and systematic parallax errors in quadrature. The last row counts accepted along-scan CCD measurements and the distinct field-of-view transits that contain them.}
\label{tab:astrometry}
\begin{tabular}{@{}lcc@{}}
\toprule
Quantity & MWC 656 & TC\\
\midrule
\texttt{source\_id} & 1982359580155628160 & 1982359580155628672\\
$\alpha,\delta$ (deg) & $340.73873941,\ +44.72172336$ & $340.74502744,\ +44.71961457$\\
$G$, $G_{\rm BP}-G_{\rm RP}$ (mag) & $8.717,\ 0.276$ & $12.601,\ 0.200$\\
Raw parallax (mas) & $0.4666\pm0.0087$ & $0.4391\pm0.0065$\\
Corrected parallax (mas) & $0.5239\pm0.0087\pm0.0070$ & $0.4961\pm0.0065\pm0.0070$\\
Parallax-inversion distance (kpc) & $1.909^{+0.042}_{-0.040}$ & $2.016^{+0.040}_{-0.038}$\\
$\mu_{\alpha*}$ ($\masyr$) & $-3.4333\pm0.0042$ & $-3.4354\pm0.0029$\\
$\mu_\delta$ ($\masyr$) & $-3.1189\pm0.0043$ & $-3.0670\pm0.0032$\\
Six-parameter solution code, RUWE & 95,\ 1.066 & 95,\ 1.028\\
Along-scan excess noise (mas) & $0.046$ & $0.020$\\
Visibility periods & 52 & 52\\
Accepted CCD measurements / transits & 1048 / 119 & 958 / 109\\
\bottomrule
\end{tabular}
\end{table*}

Subtracting the DR4 \texttt{tentative\_parallax\_bias} for each source yields individual parallax-inversion distances of $1.909^{+0.042}_{-0.040}$~kpc for \mwc\ and $2.016^{+0.040}_{-0.038}$~kpc for TC. These include a systematic uncertainty of $7\,\mu$as on the bias correction, added in quadrature to the formal parallax error. This allowance is the sum of the typical formal ($\approx2\,\mu$as) and systematic ($\approx5\,\mu$as) uncertainties of the bias estimate \citep{Lindegren2026}, as adopted by \citet{GaiaCollaboration2026}. We adopt the distance of \mwc\ for the inner binary. The DR4 {\tt GSP-Phot} \citep{Andrae2023, Creevey2026} distances are 1.94~kpc for \mwc\ and 1.89~kpc for TC. GSP-Phot uses the measured parallax alongside the BP/RP spectra and $G$ magnitude and assumes a single star. Its distances therefore share information with the astrometric estimates, and the single-star assumption is not valid for the Be binary.\footnote{\href{https://gea.esac.esa.int/archive/documentation/GDR4/Data_analysis/chap_cu8par/sec_cu8par_apsis/ssec_cu8par_apsis_gspphot.html}{\gaia\ DR4 documentation, section 16.3.3.}}

Taking TC minus \mwc, the parallax difference is $-28\pm11\,\mu$as ($2.6\sigma$ formal error). The systematic errors of the bias correction are correlated between sources to a degree that depends on their magnitudes and positions \citep{Lindegren2026}. They cancel if fully correlated; if independent, they raise the uncertainty to $\pm15\,\mu$as ($1.9\sigma$). 

To check how sensitive the catalogue parallax difference is to the standard pipeline choices adopted by the \gaia\ team, we also refitted the DR4 epoch-level astrometry of both stars, giving equal weight to each field-of-view source transit, and find a parallax difference (TC minus \mwc) of $-14\pm16\,\mu$as, consistent with zero. To estimate the uncertainty, we resampled the 106 shared transits in pairs and the remaining transits individually (Appendix~\ref{app:transit_parallax}).

\subsection{A parallax check with visual binaries}\label{sec:visual_binaries}

To assess the $2.6\sigma$ catalogue parallax offset, we conduct a comparison against DR4 parallax differences in visual binaries whose measured relative orbits establish a common distance to high precision.

\citet{Chulkov2022} identified 753 such pairs in the Sixth Catalog of Orbits of Visual Binary Stars (ORB6) for which \gaia\ EDR3 resolved both components. We selected 135 pairs with grade~1--3 orbits, excluding flagged chance alignments, as defined by them. We required a unique probable DR3--DR4 match for each star and checked the relative positions of the two components, imposing no cut on DR4 parallax agreement. Both component stars have DR4 main-catalogue parallaxes in 88 pairs, and 58 of these have tentative parallax-bias estimates. In each of these system, a line-of-sight separation of twice the orbital semimajor axis would produce a parallax difference smaller than $0.05\sigma_\Delta$, where $\sigma_\Delta$ is the quadrature sum of the two formal parallax errors.

\begin{figure}
\centering
\includegraphics[width=\columnwidth]{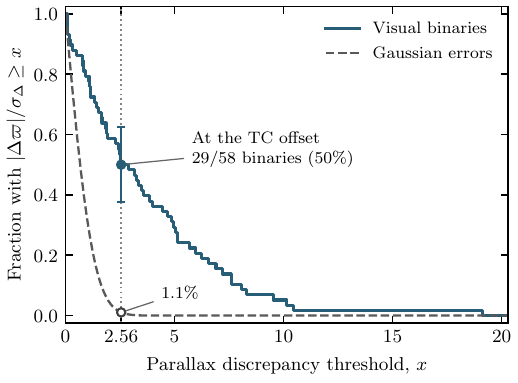}
\caption{A test of systematic parallax differences across known visual binaries. The figure shows the cumulative fraction of 58 visual binaries with grade~1--3 orbits whose absolute bias-corrected DR4 parallax difference exceeds or equals each threshold $x$, in units of the combined formal error $\sigma_\Delta$. At the \mwc--TC threshold of $x=2.56$ (vertical dotted line), the filled point gives the observed fraction and its bar the 95~per cent Wilson interval. The open point gives the fraction expected at the same threshold for a common parallax and independent Gaussian errors (dashed curve).}
\label{fig:visual_binary_parallax}
\end{figure}

After bias correction, 50 of the 58 binaries have an absolute parallax difference at least as large as the $27.8\,\mu$as measured for \mwc\ and TC. Scaling by each pair's $\sigma_\Delta$, 29 of the 58 reach or exceed the \mwc--TC value of $|\Delta\varpi|/\sigma_\Delta=2.56$ (Fig.~\ref{fig:visual_binary_parallax}). The latter fraction is 50~per cent (95~per cent Wilson interval 38--62~per cent). For stars at a common parallax with independent Gaussian errors of the quoted size, the expected fraction is 1.1~per cent. We fitted the signed differences (fainter minus brighter) with a common Gaussian mean $\mu$ and a standard deviation $k\sigma_{\Delta,i}$ for each pair $i$. The fit gives $\mu=+17.5\,\mu$as and $k=5.05$. For TC and \mwc, $\sigma_\Delta=10.9\,\mu$as gives a fitted dispersion of $54.9\,\mu$as. Their signed difference of $-27.8\,\mu$as lies 0.82 fitted standard deviations below the mean. A parallax offset of this formal significance is therefore common among the resolved binaries in our sample. The separations between the comparison binaries span $0.4$--$6.5$~arcsec, whereas TC lies $17.8$~arcsec from \mwc. The visual-binary sample is well-suited for this parallax check because the binary components are unambiguously gravitationally bound. But it should be kept in mind that \gaia\ errors are usually underestimated most for sources with closer companions within a few arcsec \citep{ElBadry2021}, and orbital motion adds further scatter, so the calibrated standard-deviation offset above likely overstates how often a similar effect arises at the separation of TC.

\subsection{Relative proper motion}\label{sec:motion}

When assuming association, we use the inverse-variance weighted mean corrected parallax, $0.5059\pm0.0052\pm0.0070$~mas, or $d_{\rm pair}=1.977^{+0.035}_{-0.034}$~kpc. The weights use the formal errors only, and the $7\,\mu$as systematic is added
after averaging.

Taking TC minus \mwc, the proper-motion differences are $-0.0022\pm0.0051~\masyr$ in right ascension ($\mu_{\alpha*}$) and $+0.0520\pm0.0054~\masyr$ in declination. The magnitude of the proper-motion difference is $0.0520\pm0.0054~\masyr$. At $d_{\rm pair}$, this corresponds to a relative transverse speed of $0.49\pm0.05$~\kms. 

Systematic errors of a few tens of $\mu{\rm as\,yr^{-1}}$ are small compared with the common motion of 4.6~$\masyr$, though these are relevant for the small difference between the two stars. Differential perspective over the 17.8-arcsec separation contributes less than $10^{-3}~\masyr$. A larger term could arise because the reference frame of bright stars rotates slightly with respect to extragalactic sources. In EDR3, this rotation varied with magnitude for $G<13$ and reached up to $80~\mu{\rm as\,yr^{-1}}$ \citep{CantatGaudinBrandt2021}. A rotation common to both stars cancels in their difference, because they lie only 18~arcsec apart. Only a change in the rotation between $G=8.7$ (\mwc) and $G=12.6$ (TC) would enter. For 54 radio stars with $G<13$, \citet{Xu2026} find a residual DR4 spin of $24~\mu{\rm as\,yr^{-1}}$, and only one orientation component of the frame changes significantly with magnitude. If the rotation nevertheless differed by a comparable amount between $G=8.7$ and 12.6, the true proper-motion difference could lie anywhere within about $\pm24~\mu{\rm as\,yr^{-1}}$ of the measured $52~\mu{\rm as\,yr^{-1}}$, depending on the orientation of the differential spin. At $d_{\rm pair}$ this corresponds to an additional systematic uncertainty of $\pm0.23$~\kms, so the relative transverse speed could range from about 0.27 to 0.71~\kms.

\section{Spectroscopy of the tertiary candidate}
\label{sec:obs:spec}

We obtained optical spectra of TC at two ground observatories (Section~\ref{sec:obs:data}). We use them to classify the star (Section~\ref{sec:obs:class}) and, together with the \gaia\ RVS spectra, to compare its radial velocity with the systemic velocity of \mwc\ (Section~\ref{sec:tc_rv}).

\begin{figure*}
  \centering
  \includegraphics[width=.95\textwidth]{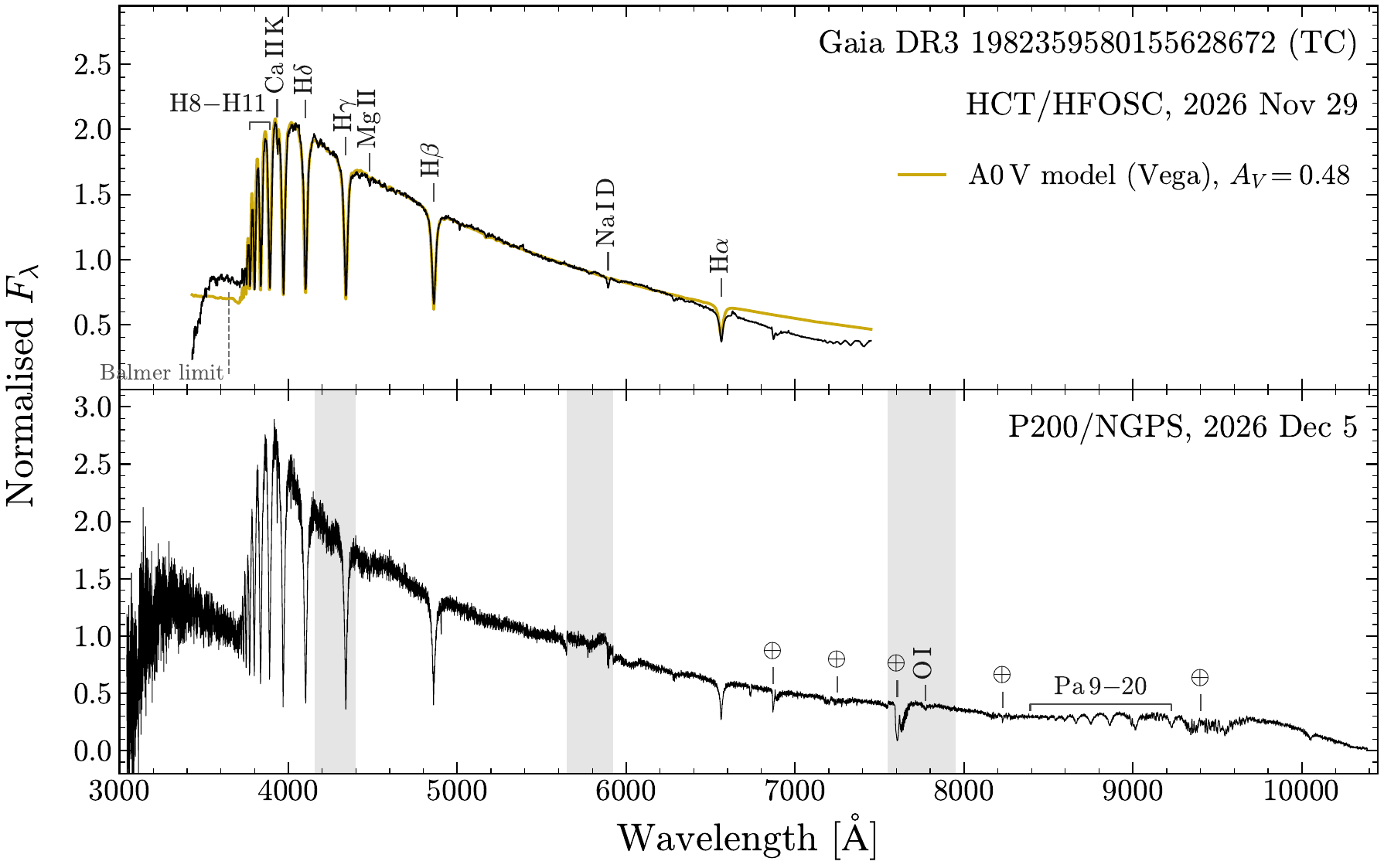}
  \caption{Optical spectra of TC. Top: HCT/HFOSC spectrum (2026 November 29, $R\approx400$--540), with the CALSPEC Vega model \citep{Bohlin2020} reddened with the \citet{Cardelli1989} law for $A_V=0.48$ and $R_V=3.1$ (gold), and normalised to unity at 5556\,\AA. The HFOSC flux falls below the model longward of $\approx6400$\,\AA\ due to flux calibration uncertainties. Bottom: Palomar/NGPS spectrum (2026 December 5) from the second exposure, covering all four channels and normalised to its median between 5500 and 5612\,\AA. Grey bands mark the dichroic crossovers near 4280, 5790 and 7750\,\AA, where adjacent channels are summed. Shortward of $\approx4200$\,\AA\ the NGPS continuum lies above the HFOSC spectrum and the model because of the flux calibration of the blue channel. The decline longward of $\approx9800$\,\AA\ and the low signal-to-noise ratio shortward of $\approx3300$\,\AA\ are also instrumental. The principal stellar, interstellar (Na\,\textsc{i}\,D) and telluric ($\oplus$) features are labelled.}
  \label{fig:spectra}
\end{figure*}

\subsection{Observations and data reduction}
\label{sec:obs:data}

\subsubsection{Himalayan Chandra Telescope}
\label{sec:obs:hct}

We obtained a low-resolution optical spectrum of TC on 2026 November 29 with the Hanle Faint Object Spectrograph Camera (HFOSC) on the 2.0-m Himalayan Chandra Telescope (HCT) at the Indian Astronomical Observatory, Hanle\footnote{\href{https://www.iiap.res.in/centers/iao/facilities/hct/hfosc/}{Indian Institute of Astrophysics, HFOSC instrument description.}}. We used Grism~7 with the 167l long slit (nominal width 1.92~arcsec), which covers 3430--7450\,\AA\ at a dispersion of 1.49\,\AA\,pixel$^{-1}$. A single 2700-s exposure began at 12:27:59\,UT, at an airmass of 1.03.

The spectrum was extracted with variance weighting after subtraction of a median sky background, wavelength calibrated against an arc-lamp exposure, and flux calibrated. Cosmic rays were manually replaced in post-processing; these were identified as those pixels lying more than $5\sigma$ above a 9-pixel running median. The signal-to-noise ratio was estimated from the rms scatter about low-order polynomial fits to line-free continuum windows. It is $\approx150$ per pixel at 4200--4450\,\AA\ and $\approx175$ between 4550 and 7150\,\AA, falling to $\approx50$ shortward of the Balmer limit. The resolving power rises from $R \approx 400$ at 4480\,\AA\ to $R \approx 540$ at 5900\,\AA.

The absolute flux scale is affected by slit losses. Longward of 6400\,\AA\ the calibrated flux also falls progressively below that of any A-type spectral energy distribution, by up to 25 per cent at 7200\,\AA, which indicates a possible mismatch in the sensitivity correction. The apparent velocities of the absorption lines also drift by several hundred \kms\ towards the blue end of the spectrum, so this spectrum is used for source classification only, using the well-calibrated range of 3950--6350\,\AA\ where relevant.

\subsubsection{Palomar Hale Telescope}
\label{sec:palomar}

On 2026 December 5 UT we also obtained two 150-s exposures of TC with the four-channel Next Generation Palomar Spectrograph (NGPS) on the 5.1-m Hale telescope. NGPS feeds its U, G, R and I channels through an image slicer. We used a slice width of 0.5~arcsec and unbinned detectors. The spectrum covers 3050--10400~\AA\ without gaps. The widths of telluric absorption lines provide an estimate of the resolving power of $R\simeq3000$ in the R and I channels.

We subtracted a master bias, divided by normalised dome flats and traced TC separately in each slice. We extracted each spectrum using the measured spatial profile and pixel variances, subtracting the local sky on either side of the trace and rejecting cosmic rays. ThAr and FeAr lines were identified using the NGPS arc templates and line lists distributed with \textsc{PypeIt}~3.0.0 \citep{Prochaska2020}. Fourth-degree fits to 29--67 lines per trace gave rms residuals of 0.026--0.074~\AA\ on a vacuum wavelength scale. A He lamp anchored the central U slice at 3188.67~\AA. The emission lines of the planetary nebula NGC~7009 provided a verification of the U solution. Two observations of Feige~110 set the flux response against its spectrum.\footnote{\url{https://ssb.stsci.edu/cdbs/current_calspec/feige110_stisnic_008.fits}}. An independent extraction based on \textsc{iraf} reduction \citep{Tody1986} provided a consistency check.

\subsection{Spectral classification}
\label{sec:obs:class}

The HCT spectrum (Fig.~\ref{fig:spectra}) is dominated by broad Balmer absorption, resolved to approximately H13, and a strong Balmer discontinuity. No obvious He\,\textsc{i} line is detected (e.g., 4026, 4471, 5876,  6678\,\AA) with equivalent-width limits below 0.06\,\AA\ ($3\sigma$). Mg\,\textsc{ii} $\lambda4481$ is clearly present, with an equivalent width of $0.25 \pm 0.03$\,\AA. Ca\,\textsc{ii}\,K is weak ($0.37 \pm 0.05$\,\AA, including any interstellar contribution), Ca\,\textsc{i} $\lambda4226$ is absent, and Fe\,\textsc{ii} is only marginally detected. The He\,\textsc{i} $\lambda4471$/Mg\,\textsc{ii} $\lambda4481$ ratio is the principal temperature criterion for late-B stars, and the He\,\textsc{i} lines fade to invisibility near A0 \citep{Garrison1994,Gray2009}; their absence places the star later than about B9. The Ca\,\textsc{ii}\,K line strengthens rapidly through the A types \citep{Gray2009}. Here its equivalent width is no larger than that measured in the same way in an A0\,V model, arguing against spectral types later than about A1.

We compared the HCT spectrum with the CALSPEC model of Vega \citep{Bohlin2020}, a Kurucz atmosphere with $T_{\rm eff} = 9550$\,K, $\log g = 3.95$ and $[{\rm M/H}] = -0.5$ computed at $R = 500$, closely matched to its resolution. We reddened the model with the \citet{Cardelli1989} law for $R_V = 3.1$ and fitted $A_V$ and a free flux scale to the line-free continuum between 3950 and 6350\,\AA. The fit yields $A_V = 0.48$, or $E(B-V) = 0.16$, with residuals of 1.1 per cent rms. For \mwc, \citet{MuellerHorn2026} derived $A_V=0.54\pm0.04$, or $E(B-V)=0.22$ with $R_V=2.45$ from the spectral energy distribution. The difference between the above estimates may be attributable to higher circumstellar reddening around the Be star.

The NGPS spectrum supports this classification and resolves the interstellar lines. The same reddened model follows its continuum and the broad wings of its Balmer and Paschen lines from 4450 to 9300\,\AA\ (Fig.~\ref{fig:spectra}), and the velocity fit in Section~\ref{sec:tc_rv} gives a projected rotation velocity $\upsilon\sin i\simeq225$~\kms. The Na\,\textsc{i}\,D doublet is resolved, with equivalent widths of $0.92\pm0.05$\,\AA\ (D2) and $0.78\pm0.04$\,\AA\ (D1). Both lines are narrow compared with the rotationally broadened photospheric lines, and the model predicts a photospheric contribution of only 0.12\,\AA, so the absorption is not photospheric. The diffuse interstellar bands at 5780\,\AA\ and 6614\,\AA\ are both detected. We therefore attribute the Na\,\textsc{i}\,D absorption to the interstellar medium. Its strength for the reddening suggests several velocity components along the 2-kpc sight line, and a small circumstellar contribution cannot be excluded.

The Balmer wings are as broad as those of the $\log g = 3.95$ model, which excludes a giant or supergiant, while the equivalent widths of H$\alpha$ to H$\delta$ are 5--10 per cent smaller than in the model, consistent with a type at or slightly earlier than A0. We adopt a spectral type of A0\,V (probable conservative range B9.5--A1, luminosity class IV--V). The dwarf sequence of \citet[][]{Pecaut2013}\footnote{\url{https://www.pas.rochester.edu/~emamajek/EEM_dwarf_UBVIJHK_colors_Teff.txt}; online version 2022.04.16.} gives $M_G=0.62$--1.16 for B9.5V--A1V stars. Integrating the unreddened and reddened Vega model over the DR4 v3.5 photon-counting passbands\footnote{\url{https://gea.esac.esa.int/archive/documentation/GDR4/Data_processing/chap_cu5pho/cu5pho_sec_photProc/cu5pho_sssec_extPhotCal.html}} gives $A_G=0.47$ and $E(G_{\rm BP}-G_{\rm RP})=0.23$~mag. With $G=12.60$ (Table\,\ref{tab:astrometry}), the corresponding dwarf distances are 1.6--2.0~kpc, and a class~IV star would lie further away. This spectrophotometric distance is consistent with the parallax distance estimated in the previous section. The observed $G_{\rm BP}-G_{\rm RP}=0.20$, against $-0.04$ for an A0V star in the same sequence, gives a colour excess of 0.24~mag, consistent with the predicted 0.23~mag.

TC is photometrically variable. \citet{Aerts2023} list it among their candidate slowly pulsating B (SPB) stars, with a dominant frequency of 2.030~d$^{-1}$ (period 11.8~h) and an amplitude of $6.5\pm0.7$~mmag in its \gaia\ DR3 $G$-band light curve. Classical SPB stars are mid-B-type variables pulsating in high-order g modes with periods of order days \citep{DeCat2002}.
\citet{Aerts2023} assigned all their g-mode candidates hotter than 8500~K to
the SPB class. TC lies at the end end of this group, where the authors cautioned that some candidates may be early A-type stars
with rotational modulation. If 2.030~d$^{-1}$ is the rotation
frequency, the radius of $2.2\pm0.4\,{\rm R}_\odot$ that \citet{Aerts2023}
derive from the DR3 luminosity and temperature gives an equatorial velocity of
$225\pm40$~\kms, fully consistent with the measured $\upsilon\sin i$
(Section~\ref{sec:tc_rv}) viewed at a high inclination.

\subsection{Radial velocity}
\label{sec:tc_rv}

We measured the velocity of TC from the NGPS spectra, using a bright star as a velocity reference, and independently from the \gaia\ RVS spectra described below. NGPS flexure can shift the wavelength scale by tens of \kms\ across a channel \citep{Nagarajan2026}. We observed HD~212487 through the same slit six minutes after the second target exposure. We fitted a 6500-K template to its photospheric lines in overlapping wavelength intervals and transferred the zero-point correction to TC separately for each slice, adopting $+7.417$~\kms\ for HD~212487 (HIP~110566; \citealt{Soubiran2018}). 

The fit to all four channels gives a barycentric velocity of $-28.5\pm1.1$ (formal) for TC. We fitted the Balmer and Paschen lines, Mg\,\textsc{ii} and weaker metal lines jointly on the native pixels of both exposures, masking interstellar and telluric features. We broadened a solar-metallicity BOSZ template \citep{Meszaros2024} with $T_{\rm eff}=9750$~K and $\log g=4.0$ to the measured instrumental resolution and fitted a common Doppler shift and projected rotation ($\upsilon\sin i\simeq225$~\kms), allowing the continuum and line depth to vary locally. The exposures give $-29.6$ and $-27.6$~\kms\ separately. Restricting the sky subtraction to the side of TC away from \mwc, to exclude any H$\alpha$ emission from the binary, and summing TC in a 25-pixel aperture gives a joint velocity of $-28.2$~\kms. The U, G, R and I channels give $-25.1$, $-45.9$, $-24.2$ and $-29.2$~\kms. The four-channel standard-deviation systematic is $\pm10.1$~\kms, but the G-channel value lies 20~\kms\ below the mean of the other three. In the independent one-dimensional reduction of the same exposures, the broad Balmer lines of TC also give discrepant velocities in the U and G channels, whereas the narrow metal lines of HD~212487 do not. We therefore attribute the G-channel offset to the measurement of broad lines on the steep continuum near the dichroic crossovers, and adopt the sample standard deviation of 2.7~\kms\ across all channels excluding G as the systematic uncertainty.

\begin{figure}
\centering
\includegraphics[width=\columnwidth]{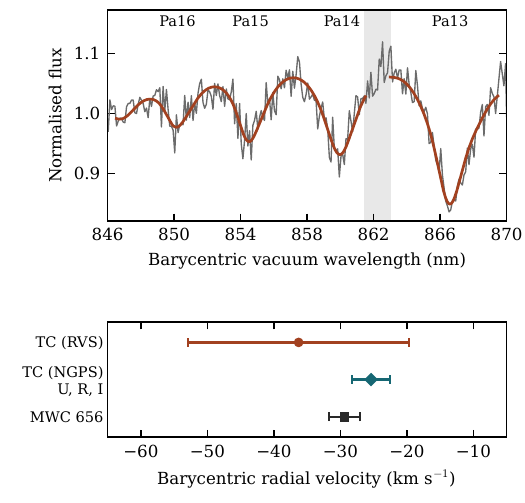}
\caption{The upper panel shows the coadded \gaia\ RVS spectrum of TC (grey), with the best-fitting A0\,V template (solid curve). For display we average four native samples per bin. The labels mark the Paschen lines. Pa16, Pa15 and Pa13 overlap the Ca\,\textsc{ii} triplet. The fit excludes the diffuse interstellar band near 862~nm (shaded). The lower panel shows the RVS (circle) and NGPS (diamond) velocities of TC and the systemic velocity of \mwc\ (square). Bars give the RVS visit-bootstrap error, the combined statistical and systematic NGPS error, and the orbital-fit uncertainty of \citet{MuellerHorn2026}, respectively.}
\label{fig:tc_rvs}
\end{figure}

The \gaia\ Radial Velocity Spectrometer (RVS) is a slitless near-infrared spectrograph with resolving power $R=\lambda/\Delta\lambda\simeq11\,500$ \citep{Cropper2018}. For each transit, the DR4 pipeline combines up to three CCD spectra into one normalised spectrum on a barycentric wavelength grid spanning 846--870~nm in steps of 0.025~nm \citep{Sartoretti2026,Blomme2026}. We retrieved all 63 DR4 transit spectra of TC from the \gaia\ Archive \texttt{EPOCH\_SPECTRUM\_RVS} product and matched each to its velocity flag by transit identifier. We coadded the fluxes on the published grid, weighting each transit by the inverse square of its median flux uncertainty and scaling that weight by the fraction of its CCDs contributing to each bin.

All 63 pipeline transit velocities carry the hot-star flag (bit~1 of \texttt{rv\_invalid\_reason}), so we measured a common Doppler shift directly from the coadded spectrum. Guided by the optical classification (Section~\ref{sec:obs:class}), we fitted a broadened A0\,V BOSZ template \citep{Meszaros2024},
fixing $[\mathrm{M/H}]=-0.14$ to the central value of the Gaia DR4
ESP-HS global metallicity estimate for TC ($-0.14\pm0.56$~dex
in \texttt{gaiadr4.ap\_hot}; \citealt{Creevey2026}). We interpolated the continuum-normalised BOSZ flux linearly in $T_{\rm eff}$, $\log g$ and $[\mathrm{M/H}]$ at each wavelength. We fitted the hydrogen Paschen lines and their Ca\,\textsc{ii} blends with a common velocity, allowing the line depth, width and continuum to vary (Fig.~\ref{fig:tc_rvs}).

Assuming a constant velocity for TC, we find $\upsilon_{\rm TC}=-36\pm17$\,\kms\ from the RVS spectra. The uncertainty is the standard deviation of 1000 bootstrap fits in which we resampled the 43 observing visits. Template choice adds a comparable systematic uncertainty. Across $T_{\rm eff}=9500$--$10\,000$~K, $\log g=4.0$--4.2 and $[\mathrm{M/H}]=-0.25$ to $+0.25$, the velocity spans $-41$ to $-31$~\kms, widening to $-41$ to $-20$~\kms\ for $\log g$ up to 4.5.

The bottom panel of Fig.\,\ref{fig:tc_rvs} summarises the radial velocities. We adopt the joint U, R and I velocity of $-25.4\pm2.9$~\kms, combining the formal error of 1.2~\kms\ and the systematic uncertainty of 2.7~\kms\ in quadrature. \citet{MuellerHorn2026} measured $\upsilon_{\rm sys}=-29.4\pm2.3$\,\kms\ for \mwc\ from photospheric He\,\textsc{i} absorption. The difference, TC minus binary, is $+4.0\pm3.7$\,\kms\ for independent measurement errors, consistent with zero.

Finally, it is worth noting that the radial velocity can be sensitive to pulsations. SPB stars with amplitudes of 7--20~mmag in the Geneva $B$ band show pulsational velocity amplitudes of 2--4~\kms\ \citep{DeCat2002}. Accounting for this possibility would require better phase coverage across the 11.8\,h period found by \citeauthor{Aerts2023}

\section{Is TC physically associated with MWC~656?}
\label{sec:discussion}

A neighbour with similar astrometry could be a chance alignment, a member of a larger co-moving population, or a bound tertiary. We investigate the first two possibilities by examining the surrounding stellar environment below. Thereafter, we consider the relative velocity and separation to determine conditions for the sources to be gravitationally bound.

\subsection{How unusual is the astrometric match?}\label{sec:field}

The Lac~OB1b association, grouped around the star 10~Lac located $5.7^\circ$ from \mwc, lies in the foreground at $542^{+14}_{-11}$~pc \citep{aschenbrenner2023}, and is thus unrelated to \mwc. To look for a population at the distance of \mwc, we searched DR4 out to $5^\circ$ ($G\leq18$). We required reliable astrometry, {\tt RUWE} $<1.4$, at least nine visibility periods, $\sigma_\varpi<0.15$~mas, and a bias-corrected parallax of 0.2--0.8~mas, excluding the \mwc\ binary and TC. At each star's position, we projected the space velocity of \mwc\ onto the local sky in order to account for changing perspective across the field.

Within $1^\circ$, 15 field stars agree to within 0.05~mas in parallax and $0.20~\masyr$ in proper motion. The density in the $1^\circ$--$5^\circ$ annulus predicts 9.9. Widening the cuts to 0.10~mas and $0.50~\masyr$ gives 114 stars for 116.7 expected. So there is no significant evidence for a substantial extended stellar grouping, at least on degree scales. However, a previously unidentified sparse or dispersed population cannot be ruled out, and some evidence for such a loose association on intermediate scales is disucssed in Appendix~\ref{app:extended_association}.

To estimate how often a bright field star could match the astrometry of \mwc\ and lie as close on the sky as TC by chance, we selected \emph{Gaia} DR4 sources with $G\leq13$ that passed the quality cuts above. We required each source's bias-corrected parallax to agree with that of \mwc\ to within $0.10$~mas. At each source's sky position, we predicted the proper motion it would project on the sky if it shared the three-dimensional velocity and distance of \mwc. We retained sources for which the magnitude of the difference between the measured and predicted proper-motion vectors was at most $0.50~\mathrm{mas\,yr^{-1}}$. We then counted matches in two concentric annuli centred on \mwc. Both excluded the central disc out to TC's angular separation, $\theta_{\rm TC}=17\farcs8$, so that TC did not contribute to the background estimate. The annuli with outer radii of $5^\circ$ and $10^\circ$ contained 55 and 354 matches, giving surface densities of $0.701$ and $1.130~\mathrm{deg}^{-2}$, respectively. The central disc subtends $A_{\rm TC}=7.668\times10^{-5}~\mathrm{deg}^{2}$. For a uniform Poisson field of surface density $\Sigma$, the probability of at least one chance match within the angular radius defined by this disc is $P_{\rm sky}=1-\exp(-\Sigma A_{\rm TC})$ \citep{Bloom2002}. The $5^\circ$ and $10^\circ$ background estimates therefore give $P_{\rm sky}=5.37\times10^{-5}$ and $8.66\times10^{-5}$, respectively.

We also repeated the companion search using the displaced-target method of \citet{Knigge2022}. Here we allowed for orbital proper motion and searched to $10^5$~au {\em without} a magnitude cut (details can be found in Appendix~\ref{app:field}). For an assumed total mass of $11.1\,\msun$, 14 control positions yield a candidate. Only two yield a match at least as good as TC in parallax and proper motion. The resulting coincidence frequency of $2\times10^{-3}$ applies to the full search per target, whereas the surface-density estimate applies to a bright neighbour within the observed separation. Both make a random field alignment unlikely, though a star of common origin could still be unbound. We also note that these are tests for astrometric match only, not considering the additional radial-velocity consistency. 

TC was discovered entirely serendipitously. In order to assess the impact of a `look-elsewhere effect', we conducted an identical population test for the prevalence of putative wide companions around other Be stars. A catalogue of around 130 early-type Be stars of similar brightness and distance was examined using the same search. This returns candidates for 22~per~cent of hosts across the population, against 14~per~cent of control apertures. But only one of these candidates is comparable to TC in astrometric agreement, relative brightness and projected separation  (Appendix~\ref{app:be_comparison}).

\subsection{Can the pair be bound?}\label{sec:binding}

At $d_{\rm pair}$, the projected separation is $s=3.52\times10^4$~au ($0.170$~pc). Adopting an illustrative A0\,V dwarf mass of $2.18\,\msun$ for TC (Section~\ref{sec:obs:class}) and the spectroscopic masses of $7.4$ and $1.48\,\msun$ for the inner pair \citep{MuellerHorn2026} yields $M_{\rm tot}=11.06\,\msun$. At true separation $r\geq s$, binding requires $\upsilon_\perp^2+\Delta \upsilon_r^2<2GM_{\rm tot}/r$. The largest possible escape speed is
\begin{equation}
  \upsilon_{\rm esc}(s)=0.75\left(\frac{M_{\rm tot}}{11.06\,\msun}\right)^{1/2}
                  \left(\frac{s}{3.52\times10^4~{\rm au}}\right)^{-1/2}~\mathrm{km\,s^{-1}} .
 \label{eq:escape}
\end{equation}
The measured transverse speed of $0.49\pm0.05$~\kms\ is comparable to the circular speed at the projected separation, $\upsilon_{\rm circ}=\upsilon_{\rm esc}/\sqrt{2}=0.53$~\kms, as expected for a bound orbit. Its uncertainty is formal, and frame systematics could shift it by up to $\approx$\,0.23~\kms\ (Section~\ref{sec:motion}). Over that range the allowance for relative radial motion at $r=s$ ranges over 0.23~\kms\ to 0.70~\kms. 
The uncertainty on the measured difference, 3.7~\kms\ (Section~\ref{sec:tc_rv}), is about 6.5 times the nominal allowance of 0.57~\kms. A larger separation would tighten this requirement further. A line-of-sight depth equal to $s$ would change the parallax by only $0.044\,\mu$as. Establishing binding therefore requires substantially better systemic velocities for \emph{both} components, and an estimate of their true separation. At this precision, differences in gravitational redshift and line formation between a Be star with a decretion disc and an A-type dwarf also matter. Pairs unbound by stellar encounters tend to separate with very small relative velocities \citep{JiangTremaine2010}, so co-motion alone does not establish binding. The pulsational variability could also introduce RV variations of a few \kms\ (Section\,\ref{sec:tc_rv}).

For comparison, the projected separation of the V404~Cyg triple is about one tenth that of \mwc\ and TC \citep{Burdge2024}. At the same total mass, its escape-speed ceiling would be $2.4$~\kms\ (Appendix~\ref{app:v404}). Galactic tides are not expected to destablise the wider pair: its separation lies well inside the tidal (Jacobi) radius, which is 1.7~pc for a pair of solar-mass stars \citep{JiangTremaine2010} and grows as $M_{\rm tot}^{1/3}$.

\subsection{Implications if TC is bound}\label{sec:survival}

{\em If} TC is bound, its orbit records how the inner binary lost mass. At $a=s$, the outer period is about 2~Myr. A stripped star of $1.48\,\msun$ descends from a progenitor of 6.0--6.7\,$\msun$ in the solar-metallicity models of \citet{Gotberg2018}, so the donor shed 4.5--5.2\,$\msun$. Case~B transfer can remove most of the envelope on the donor's thermal time-scale. At core hydrogen exhaustion, a non-rotating, solar-metallicity $6\,\msun$ MIST model has $R=6.5\,{\rm R}_\odot$ and $L=2.5\times10^3\,{\rm L}_\odot$ \citep{Choi2016}, giving $GM^2/(RL)\simeq7\times10^4$~yr. Mass escaping on this time-scale would act nearly impulsively on the outer orbit. Present-day winds act slowly and are weak by comparison. At the rates found by \citet{MuellerHorn2026}, $10^{-7.5}$ and $10^{-8.5}\,\msun\,{\rm yr}^{-1}$ for the stripped star and the Be star, 10~Myr of mass loss would remove $0.35\,\msun$ and widen the outer orbit adiabatically by 3~per~cent.

If mass loss from the inner orbit is instantaneous relative to the timescale of the outer orbit, the tertiary will remain bound provided that it retains a fraction of at least $1-r/2a$ of its mass, where $r$ is the outer separation at that moment \citep{Hills1983}. For a circular outer orbit, the triple must retain at least half its mass to remain bound. Fully non-conservative transfer, in which the Be star accreted none of the 4.6--5.2\,$\msun$, would leave 68--71~per~cent of the triple's mass. A circular outer orbit would survive, widening by a factor of 1.7--1.9 and acquiring an eccentricity of 0.4--0.5.\footnote{$e_{\rm final}=M_{\rm lost}/M_{\rm final}$ and
$a_{\rm final}=[M_{\rm final}/(M_{\rm final}-M_{\rm lost})]
a_{\rm initial}$.} For a thermal eccentricity distribution and random orbital phases, about 90~per~cent of outer orbits survive; the superthermal distribution found for wide binaries \citep{Hwang2022} would lower this slightly. The survival of TC therefore sets no useful limit on the accretion efficiency of the inner binary. 

The outer orbit is particularly sensitive to recoil of the inner binary. For a circular orbit of radius $s$, the relative orbital speed is $\upsilon_{\rm circ}=0.53$~\kms. In the absence of accompanying mass loss, an instantaneous change in the inner binary's centre-of-mass velocity exceeding $\upsilon_{\rm esc}+\upsilon_{\rm circ}=1.27$~\kms\ would unbind TC irrespective of the impulse direction, whereas an impulse smaller than $\upsilon_{\rm esc}-\upsilon_{\rm circ}=0.22$~\kms\ would leave it bound for all directions. An initially tighter outer orbit could tolerate a larger impulse. Asymmetries in the mass outflow tied to the inner orbital phase may average out over the duration of mass transfer, although a persistent directional asymmetry could impart a substantial recoil. If TC has remained bound throughout the evolution of the inner binary, its survival disfavours a large impulsive acceleration when the outer orbit was as wide as it is today. This is also consistent with, though not proof of, the absence of a kicked compact object in the system \citep[e.g., ][]{DashwoodBrown2026}.

At the binary's DR4 distance and Galactic latitude $b=-12\fdg4$, its vertical displacement relative to the Sun is $d\sin b=-410$~pc. Adopting the solar height of 24~pc and the other Galactic constants of \citet[based on \citealt{Reid2014}]{Gandhi2019} gives $z\simeq-385$~pc.  \citet{DzibJaron2025} reported a height of 442~pc below the plane from the DR3 distance of $2.06\pm0.08$~kpc, before the solar-height correction. Using the emission-line systemic velocity of $-14.1$~\kms, they inferred a peculiar speed of $11.2\pm2.3$~\kms\ and argued for formation in situ at high Galactic latitude. With the DR4 astrometry and the photospheric systemic velocity of \citet{MuellerHorn2026}, and resampling both the measurements and the Galactic constants, we obtain $10.9^{+3.7}_{-2.7}$~\kms\ relative to Galactic rotation. The present speed does not test a disc origin, however. The vertical velocity component, $+5.7\pm1.1$~\kms, is directed towards the plane, so the binary has recently passed its maximum distance from the plane. In the potential of \citet{Kuijken1989}, reaching this height requires about 27~\kms\ at the plane, and the system would have left the plane about 28~Myr ago. This is shorter than the age of the system, which is set by the donor; a $6.0$--$6.7\,\msun$ progenitor leaves the main sequence after roughly 40--60~Myr in non-rotating solar-metallicity models \citep{Choi2016}, and the stripped star has since also spent part of its helium-burning lifetime. The travel time therefore does not strictly exclude a disc origin. A bound tertiary would fit formation in situ. But if the system was instead launched from the disc, all three stars received this velocity to within $\sim1$~\kms.

A bound TC could also serve as a reference star for the inner binary. Its systemic radial velocity would match the binary's centre-of-mass motion to within 0.57~\kms\ (Section~\ref{sec:binding}), free of the circumstellar effects that give the Be-star velocities a jitter of 10~\kms\ \citep{MuellerHorn2026} though possibly subject to small pulsational variations (Section\,\ref{sec:tc_rv}). The two published systemic velocities of the binary differ by 15~\kms. \citet{Casares2014} obtained $-14.1\pm2.1$~\kms\ from Fe\,\textsc{ii} and He\,\textsc{ii} disc emission lines, whereas \citet{MuellerHorn2026} obtained $-29.4\pm2.3$~\kms\ from photospheric He\,\textsc{i} absorption. The NGPS velocity of TC differs from the latter by $1.1\sigma$ and from the former by $3.1\sigma$ (Section~\ref{sec:tc_rv}). If the radial velocity difference of the pair is as small as its transverse one, the NGPS measurement therefore favours the photospheric systemic velocity. Its photospheric abundances would likewise record the birth composition against which to judge the nitrogen-enriched, carbon- and oxygen-depleted surface of the Be star \citep{MuellerHorn2026}, and hence whether that star accreted CNO-processed material, assuming that it is not chemically peculiar. If TC formed with \mwc\ and evolved as a single star, fitting its luminosity, colour and projected rotation with rotating stellar models \citep{Brandt2015} could constrain the system age independently of the inner binary's mass-transfer history.

\section{The photocentre orbit of MWC~656}\label{sec:orbit}

\begin{figure*}
\centering
\includegraphics[width=.87\textwidth]{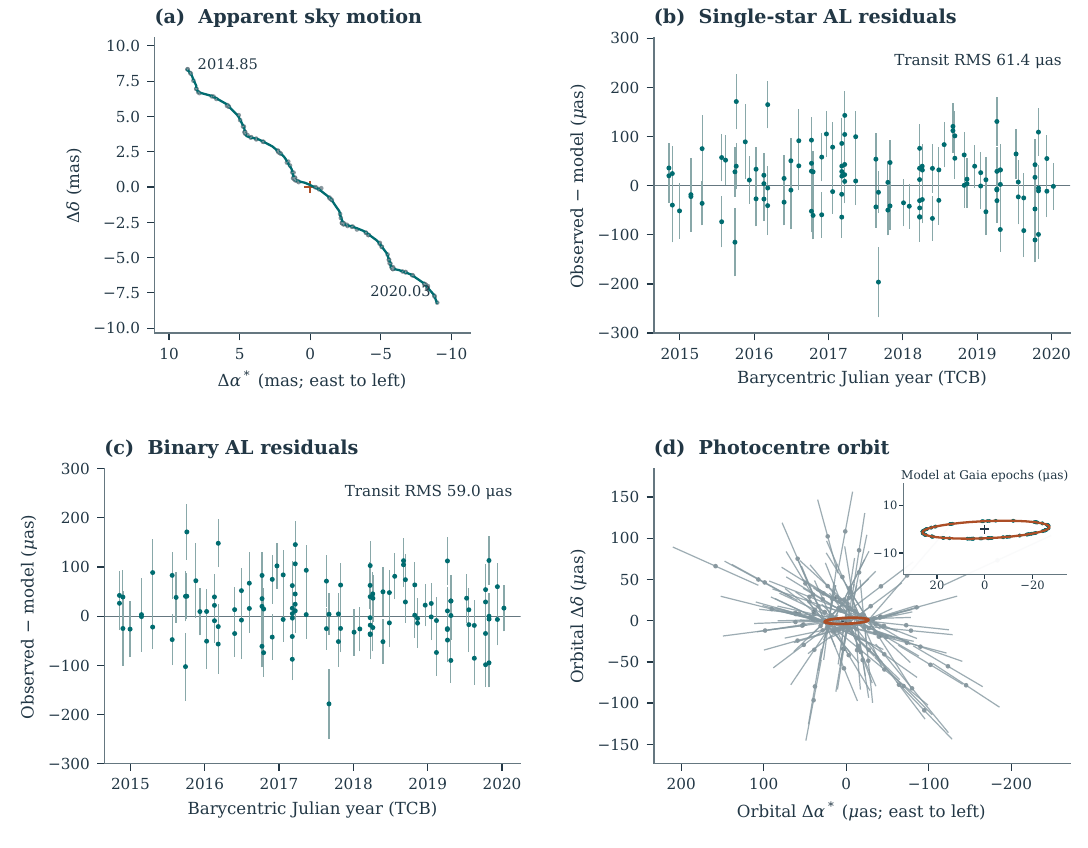}
\caption{\textit{Gaia} DR4 epoch astrometry of the central binary in MWC~656. The fits use 1048 accepted along-scan (AL) CCD measurements; points show variance-weighted means for 119 transits. (a) Apparent photocentre motion relative to the J2017.5 tangent point ($\alpha=340\fdg738739$, $\delta=44\fdg721723$; cross). The track includes position, proper motion, annual parallax and the fitted orbital displacement. Between transits we interpolate the correction from Earth-based parallax factors to the published \textit{Gaia} factors. (b,c) AL residuals on a common scale for the six-parameter single-star model and for the same six terms refitted with an orbit fixed to the spectroscopic ephemeris ($P=59.037$~d, $e=0.071$). Adding the orbit slightly reduces the rms of transit means. Bars give nominal $1\sigma$ errors on the means, treating CCDs within each transit as independent and adding 0.096~mas of jitter in quadrature to each CCD error, as fitted in the single-source model (Appendix~\ref{app:orbit}). (d) Photocentre displacement relative to the barycentre after removal of the single-star terms. The bars follow the scan direction. The inset enlarges the fitted ellipse and marks its sampled phases. Its semi-major axis is 26.7~$\mu$as. Whole-transit sign flips give $p=0.056$ at the spectroscopic ephemeris, and the conservative 95~per cent upper limit is 60.6~$\mu$as (Appendix~\ref{app:orbit}).}
\label{fig:mwc656_epoch_astrometry}
\end{figure*}

\begin{figure}
\centering
\includegraphics[width=\columnwidth]{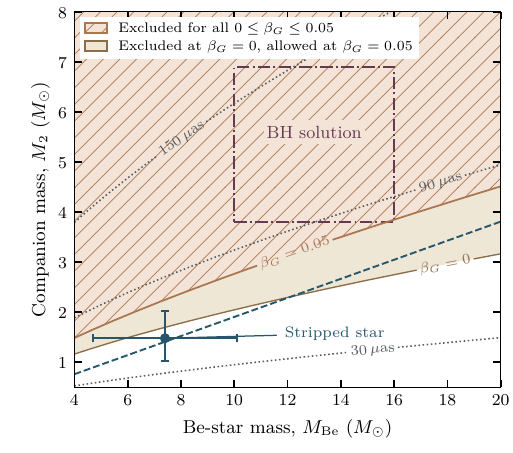}
\caption{Constraints on the component masses of MWC~656 from \gaia\ DR4 epoch astrometry at $P=59.037$~d and $d=1.909$~kpc. Grey dotted contours give the predicted photocentre semi-major axis for a dark companion. Hatching marks mass pairs that exceed the 95~per cent upper limit of $60.6\,\mu$as for any companion contribution between 0 and 5~per cent of the total $G$-band light. The lower and upper edges of the shaded, unhatched band give this limit for $\beta_G=0$ and $\beta_G=0.05$, respectively, where $\beta_G$ is the companion's fraction of the total $G$-band light. Within the band, a sufficiently luminous companion satisfies the limit. In the white region all light fractions in this range satisfy the limit. The filled point and bars show the stripped-star mass estimates and their marginal uncertainties, and the dashed line gives the spectroscopic mass ratio $M_{\Be}/M_2=5.25$ \citep{MuellerHorn2026}. The box spans the Be-star masses adopted ($10$--$16\,\msun$) and the black-hole masses inferred ($3.8$--$6.9\,\msun$) by \citet{Casares2014}.}
\label{fig:parameterspace}
\end{figure}

The orbit of the inner companion tests its nature independently of the spectroscopy. At the binary's own parallax distance of 1.909~kpc (Section~\ref{sec:data}), the stripped-star and black-hole models predict photocentre orbits of different sizes.

For stars of mass \mbe\ and $M_2$ in an orbit of period $P$, Kepler's third law gives the relative semi-major axis $a$. At distance $d$, the photocentre then moves on an orbit with angular semi-major axis
\begin{equation}
  a^3=\frac{G(M_{\Be}+M_2)P^2}{4\pi^2},\qquad
  \alpha_{\ph}=\frac{a}{d}\left|\frac{M_2}{M_{\Be}+M_2}-\beta_G\right|,
  \label{eq:axis}
\end{equation}
where $\beta_G$ is the fraction of the total $G$-band light supplied by the companion \citep{chevalier2023}. We assume that the light of each component, including the Be decretion disc, is centred on its star and that $\beta_G$ is constant.

For the stripped-star model, \citet{MuellerHorn2026} find $M_{\Be}=7.4\pm2.7\,\msun$, $M_2=1.48^{+0.55}_{-0.46}\,\msun$, $P=59.037\pm0.014$~d and $e=0.071\pm0.028$, and estimate from their composite spectral model that the companion supplies less than 5~per cent of the optical flux (their section~6). The central masses predict a relative orbit of 0.322~mas, and $\beta_G=0.05$--0 gives $\alpha_{\ph}=0.038$--0.054~mas. Their Be-star velocity semi-amplitude, $K_{\Be}=16.5\pm3.1$~\kms, gives a check that does not depend on the adopted masses. The projected Be-star orbit, $a_{\Be}\sin i=K_{\Be}P(1-e^2)^{1/2}/2\pi$, subtends $0.047\pm0.009$~mas. For a dark companion the photocentre follows the Be star, so $\alpha_{\ph}=(0.047\pm0.009~{\rm mas})/\sin i$, or 0.053~mas at their inclination of $62^\circ$. For the black-hole model of \citet{Casares2014}, we adopt mid-range masses $(M_{\Be},M_2)=(13,5.3)\,\msun$, $P=60.37$~d, $e=0.10$ and $\beta_G=0$. The relative orbit is then 0.416~mas and the photocentre orbit 0.120~mas. Across their full quoted range of masses ($M_{\Be}=10$--$16\,\msun$, $M_2=3.8$--$6.9\,\msun$),  $\alpha_{\ph}\geq0.081$~mas.

The DR4 epoch astrometry records the along-scan position of the unresolved photocentre as the image crosses each CCD \citep{Hernandez2026}. We queried the ESA \gaia\ Archive DataLink service with the binary's source identifier (\texttt{1982359580155628160}) and downloaded its \href{https://gea.esac.esa.int/data-server/data?RETRIEVAL_TYPE=EPOCH_ASTROMETRY&ID=Gaia+DR4+1982359580155628160}{\texttt{EPOCH\_ASTROMETRY}} product. We unpacked the CCD measurements from 146 field-of-view transits and retained those used in the DR4 along-scan solution (\texttt{used\_by\_agis\_al} true), giving 1048 measurements in 119 transits over 5.17~yr. DR4 publishes a six-parameter single-source solution for \mwc\ and no non-single-star orbital solution.

The orbital period is close to the 63-d precession period of the \gaia\ spin axis. Near this period, orbital phase and scan direction are correlated, so some orbital orientations are poorly sampled and scan-angle-dependent systematics can mimic orbital motion \citep{Holl2023}. We therefore assessed significance and limits with the actual transit times and scan angles. We fitted the accepted measurements with the five astrometric parameters, the pseudocolour and the four Thiele--Innes constants, fixing the period, eccentricity and periastron time at the spectroscopic ephemeris. The fitted photocentre semi-major axis is 0.027~mas (Fig.~\ref{fig:mwc656_epoch_astrometry}). When the residuals of the single-source fit are reversed in sign transit by transit, 5.6~per cent of trials give an improvement in $\chi^2$ at least as large ($p=0.056$). The evidence for orbital motion at the known period is therefore marginal. A circular fit at the 60.43-d H$\alpha$ period proposed by \citet{Zamanov2026} gives $p=0.41$. We searched periods from 5 to 10\,000~d with eccentricity free. The best trial ($P=7.77$~d) reached the imposed limit of $e=0.99$ and had a Bayesian information criterion 17 higher than the single-source fit with colour.

At the spectroscopic ephemeris, the data give a conservative 95~per cent upper limit of $\alpha_{\ph}<0.061$~mas (Appendix~\ref{app:orbit}). The predicted stripped-star orbit lies below this limit. For a dark companion and the central $K_{\Be}$, the limit requires $\sin i>0.77$ ($i>50^\circ$), consistent with the inclination of $62^{+28}_{-10}$\,deg from \citet{MuellerHorn2026}. Figure~\ref{fig:parameterspace} maps the limit onto the $(M_{\Be},M_2)$ parameter space. At $M_{\Be}=7.4\,\msun$, it excludes $M_2>1.70\,\msun$ for a dark companion and $M_2>2.25\,\msun$ for $\beta_G=0.05$. Equivalently, the astrometric mass function $f_{\rm ast}\equiv(\alpha_{\ph}/\varpi)^3(P/{\rm yr})^{-2}$ is below $0.06\,\msun$. For a dark companion $f_{\rm ast}=M_2^3/(M_{\Be}+M_2)^2$, independent of inclination because astrometry yields a direct measure of the deprojected semi-major axis; the central stripped-star and black-hole scenarios predict 0.041 and $0.44\,\msun$, respectively. A separate fit at the historical ephemeris ($P=60.37$~d, $e=0.10$) gives $\alpha_{\ph}<0.055$~mas, less than half the 0.120~mas predicted for the black-hole model. Every black-hole mass pair in the range of \citet{Casares2014} is excluded at either ephemeris. There will be dependence on the light distribution between the components, and astrometry does not  yield a direct dynamical mass for the stripped star. An optically dark $1.4\,\msun$ neutron star would give
$\alpha_{\ph}=51\,\mu$as for the nominal $M_{\rm Be}$ of \citet{MuellerHorn2026}, within our astrometric limit, though their far-UV wind lines favour a hot stripped star  since an accretion-disc
outflow capable of producing the observed N\,\textsc{v} and He\,\textsc{ii}
emission is difficult to reconcile with the low X-ray luminosity
\citep{MuellerHorn2026}.

\section{Conclusions}\label{sec:summary}
We report on a \gaia\ DR4 astrometric investigation of the Be binary \mwc\ and its environment. Our key results are as follows: 
\begin{enumerate}
\item A star 17.8~arcsec from \mwc\ shares the binary's proper motion to $0.0520\pm0.0054~\masyr$ (formal errors). The probability of a similarly bright field match within this separation is below $10^{-4}$ for the backgrounds tested, and only two of 1002 displaced searches out to $10^5$~au return a match at least as good (Sections~\ref{sec:motion} and \ref{sec:field}).
\item The catalogue parallaxes differ by $2.6\sigma$, an offset matched or exceeded in half of the catalogued visual binaries used for cross-calibration. Fits to all transits with equal weight give a parallax difference of $-14\pm16\,\mu$as (TC minus \mwc), consistent with zero (Sections~\ref{sec:data}, \ref{sec:visual_binaries} and Appendix~\ref{app:transit_parallax}).
\item Optical spectra favour A0\,V for TC, with a spectrophotometric distance consistent with its parallax. Its Palomar radial velocity, $-25.4\pm2.9$~\kms, differs from the binary's systemic velocity by $+4.0\pm3.7$~\kms, and the \gaia\ RVS spectra give a consistent velocity with larger uncertainty. At the shared distance, the relative transverse speed of $0.49\pm0.05$~\kms\ (not including systematics) is comparable to the circular speed at the projected separation and leaves at most $0.57$~\kms\ for relative radial motion if the pair is bound. The current velocities permit both a bound tertiary and an unbound co-moving neighbour (Sections~\ref{sec:motion}, \ref{sec:obs:spec} and \ref{sec:binding}).
\item At the 59-d spectroscopic ephemeris, the DR4 epoch data allow a photocentre semi-major axis up to 0.061~mas (95~per cent). The stripped-star model predicts 0.038--0.054~mas at the measured distance. At the historical black-hole ephemeris the upper limit is 0.055~mas, compared with 0.120~mas predicted for the representative model and at least 0.081~mas for any mass pair in the original black-hole range (Section~\ref{sec:orbit}, Fig.~\ref{fig:parameterspace}).
\item Around \mwc, DR4 shows at most a sparse co-moving population. Within 10~pc there is a local excess, 5 stars against 0.5 expected, of which the nearest two may form a single pair. No obvious association stands out on larger degree-scales. A dispersed group of common origin remains possible (Section~\ref{sec:field}, Appendix~\ref{app:extended_association}).
\item Among 130 early-type Be stars of similar brightness and distance, only one candidate wide companion is comparable to TC in astrometric agreement, relative brightness and projected separation (Appendix~\ref{app:be_comparison}).
\item If TC is bound, its survival does not constrain the accretion efficiency of the inner binary. Even fully non-conservative transfer would leave more than half of the triple's mass under the stripped-star scenario, and the  outer orbits would likely survive. The outer orbit does limit recoil: an impulse to the inner binary above $\approx$\,1.3~\kms\ would unbind TC for any direction (Section~\ref{sec:survival}).

\end{enumerate}

\noindent
With its 10.5-yr baseline, \gaia\ \href{https://www.esa.int/articles/about-us/directorates/science/gaia/gaia-unveils-two-billion-star-map-of-our-galaxy-and-beyond}{DR5} should refine the relative proper motion of \mwc\ and TC. The later transits will also test whether the marginal 59-d photocentre signal recurs at the spectroscopic ephemeris. High signal-to-noise spectra of both stars at $R\sim60\,000$ spanning the 59-d orbit could test the binding limit if line-profile variability and velocity zero points can be accounted for well enough to measure the systemic velocity difference to $\sim0.2$~\kms. A systematic spectroscopic survey of the field would also be valuable for testing the veracity of the candidate larger-scale stellar association. 

\section*{Acknowledgements}
This work uses observations from ESA's \gaia\ mission, processed by the \gaia\ Data Processing and Analysis Consortium (DPAC). Funding for DPAC has been provided by national institutions, in particular those participating in the \gaia\ Multilateral Agreement. We acknowledge the use of the Washington Double Star Catalog maintained at the US Naval Observatory, the DSS2 red survey (Caltech/Palomar/STScI, accessed via the ESO DSS archive), and the developers of NumPy, pandas, Matplotlib, SciPy, Astropy and OverCite \citep{numpy,pandas,hunter2007,Virtanen2020,astropy,Shariat2026}. This work is based in part on observations with the Hale Telescope at Palomar Observatory and the Himalayan Chandra Telescope at the Indian Astronomical Observatory, Hanle. 

The authors conceived the project, discovered the tertiary candidate, conducted follow-up spectroscopy and defined the manuscript structure, chance-coincidence tests and discussion. ChatGPT v6 (Pro) and Claude Opus 5.5 assisted with the core \gaia\ analysis code (including rapid DR4 querying followed by epoch-astrometry fitting) and drafting portions of text which were then heavily moderated by the authors on whom the responsibility lies for the final product. PG acknowledges Royal Society support (SRF\_R1\_241074). The authors thank UKRI STFC for support. IN is supported by the Spanish Government Ministerio de Ciencia, Innovaci\'on y Universidades and Agencia Estatal de Investigación (MCIU/AEI/10.130 39/501 100 011 033/FEDER, UE) under grant PID2024-159329NB-C22.

\section*{Data availability}
This work uses \gaia\ \href{https://doi.org/10.57780/esa-da4c46f}{DR4} and \href{https://doi.org/10.5270/esa-qa4lep3}{DR3} \citep{gaiadr3}. The catalogue solutions and epoch astrometry are available from the \href{https://gea.esac.esa.int/archive/}{ESA \gaia\ Archive} under the identifiers in Table~\ref{tab:astrometry}. We used the DR4 \texttt{gaia\_source} and \texttt{all\_source\_astrometry} tables and the epoch astrometry and RVS DataLink products. The \href{https://gea.esac.esa.int/archive/documentation/GDR4/}{DR4 data model} describes the astrometric flags and parallax-bias convention. The ground-based optical spectra can be provided by the authors upon reasonable request.

\bibliographystyle{mnras}
\bibliography{ms}
\appendix

\section{Comparison with V404 Cyg}\label{app:v404}

\begin{figure*}
\centering
\includegraphics[width=.88\textwidth]{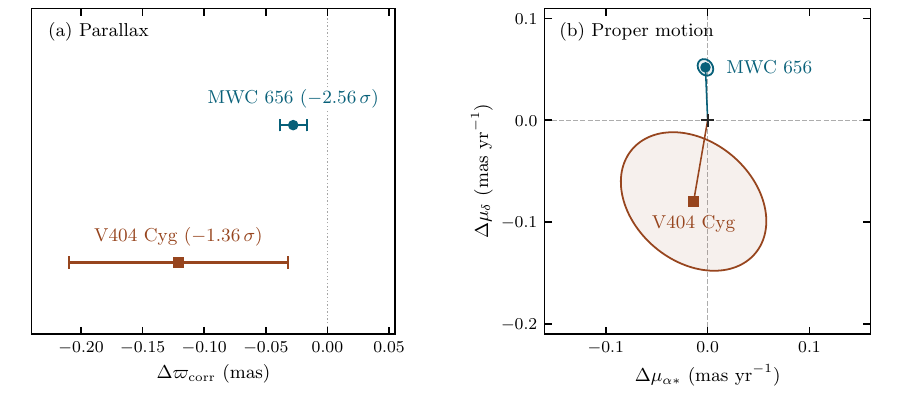}
\caption{DR4 astrometric differences for MWC~656 and its candidate tertiary (circles) and for the V404~Cyg pair (squares), taking the outer star minus the inner binary. (a) Parallax differences after subtracting each star's tentative parallax bias. Bars give the formal $1\sigma$ uncertainty on each difference. Labels express the signed offsets in units of that uncertainty. (b) Segments join zero relative proper motion (cross) to the measured offsets in $(\Delta\mu_{\alpha*},\Delta\mu_\delta)$. Their lengths are $0.0520~\masyr$ for MWC~656 and $0.081~\masyr$ for V404~Cyg. Dashed lines mark zero offset in each component. Ellipses enclose the 68.3~per cent joint confidence regions for Gaussian errors, using the sum of the two stars' catalogue proper-motion covariance matrices. The uncertainties omit cross-source calibration errors.}
\label{fig:v404}
\end{figure*}

The angular separation of the V404~Cyg pair  corresponds to $3.5\times10^3$~au \citep{Burdge2024} at its radio-parallax distance of $2.39\pm0.14$~kpc \citep{Miller-Jones2009}. For the mass adopted for \mwc\ and TC, this gives an escape-speed ceiling of $2.4$~\kms. Figure~\ref{fig:v404} compares the DR4 measurements. For V404~Cyg the differential proper motion is $(-0.014\pm0.047,-0.080\pm0.045)~\masyr$. The absolute errors in both components are significantly larger than for \mwc\ and TC.

\section{Another close visual neighbour?}\label{app:qc}
Our initial DR3 search also selected a $G=12.81$ star only $2.47$~arcsec from \mwc\ at position angle $99^\circ$ (\texttt{source\_id} Gaia DR3 1982359580151499008, shown as the dashed square in Fig.\,\ref{fig:field}). The Washington Double Star Catalog lists a likely counterpart as ES~1348 (WDS~22430+4443), first observed in 1914 at $2.7$~arcsec and $102^\circ$. Its latest listed separation and position angle are $2.50$~arcsec and $100^\circ$ \citep{Mason2001}. The source is also present in archival {\em HST} imaging. The DR3 proper motion was $(\mu_{\alpha*},\mu_\delta)=(-3.31\pm0.08,-3.29\pm0.09)~\masyr$, close to the binary's $(-3.48,-3.16)~\masyr$ in the same release. Its DR3 parallax was $0.331\pm0.099$~mas. These consistent values (albeit with larger uncertainties) together with its small angular separation gave it a high probability of association with \mwc. We therefore considered this source as a possible fourth component (QC).

However, its DR3 single-source fit was poor (RUWE 2.97), with no published BP or RP photometry, and multiple image peaks in 12~per cent of the windows.  
QC has no counterpart in the primary DR4 catalogue, despite its brightness. Two entries in DR4 \texttt{all\_source\_astrometry} fall within 3~mas of the DR3 position propagated to J2017.5. They belong to the same duplicate group and both solutions used only blended transits. The preferred astrometric record (1982359580159345280) has $\varpi=0.967\pm0.111$~mas and RUWE 7.72. The other record (1982359580159345408) has $\varpi=0.943\pm0.113$~mas and RUWE 9.16. Their poor fits preclude a useful distance comparison. The main-catalogue omission is striking for a long-known visual double. Spectroscopy and additional astrometry from DR5 could test whether QC shares the binary's distance and motion. 

\section{Displaced-target search}\label{app:field}
Following \citet{Knigge2022}, we estimated how often the local field yields a star that matches \mwc\ at least as closely as TC in parallax and proper motion. We repeated the companion search at nearby sky positions, retaining the binary's parallax, proper motion and uncertainties. At its bias-corrected parallax, a projected separation of $10^5$~au subtends a search radius of $R=52.39$~arcsec. We placed the aperture centres on a hexagonal grid with spacing $2.01R$. Requiring each aperture to lie entirely within $30$~arcmin of \mwc\ left 1002 non-overlapping control apertures in addition to the central target aperture.

In each aperture, DR4 sources with reliable astrometry and a catalogue parallax signal-to-noise ratio of at least five before bias correction were selected. We compared each source with \mwc\ using two quantities. The first, $z_\varpi$, is the absolute difference between their bias-corrected parallaxes divided by their formal parallax errors added in quadrature. For the second, we allowed for the relative proper motion of a companion on a circular orbit. At angular separation $\theta$ from the aperture centre, the maximum projected circular speed corresponds to
\begin{equation}
 \mu_{\rm orb}=0.199
 \left(\frac{M_{\rm tot}}{\msun}\right)^{1/2}
 \left(\frac{\varpi_{\rm MWC}}{{\rm mas}}\right)^{3/2}
 \left(\frac{\theta}{{\rm arcsec}}\right)^{-1/2}\,\masyr ,
\end{equation}
where $\varpi_{\rm MWC}$ is the corrected parallax of \mwc. We used the two inner-binary models of Section~\ref{sec:orbit} and adopted $2.18\,\msun$ for TC in both. The stripped-star model gives $M_{\rm tot}=(7.4+1.48+2.18)\,\msun=11.06\,\msun$, and the historical black-hole model gives $M_{\rm tot}=(13+5.3+2.18)\,\msun=20.48\,\msun$.

The proper-motion term $z_\mu$ is zero when the measured difference $|\Delta\boldsymbol{\mu}|$ falls within the orbital allowance. Otherwise, $z_\mu=(|\Delta\boldsymbol{\mu}|-\mu_{\rm orb})/\sigma_{\Delta\mu}$, where $\sigma_{\Delta\mu}$ is the formal uncertainty along the measured difference vector, computed from the sum of the two proper-motion covariance matrices. We retained stars with $z_\varpi\leq5$ and $z_\mu\leq5$ and ranked them by $Q=(z_\varpi^2+z_\mu^2)^{1/2}$. Smaller scores indicate closer agreement relative to the measurement errors. We counted a control aperture once if its best candidate scored $Q\leq Q_{\rm TC}$ at the same assumed mass.

TC is the only candidate in the target aperture under either model. Its proper-motion difference ($0.0520\,\masyr$) falls within both orbital allowances ($0.0595$ and $0.0810\,\masyr$, respectively), so its score comes entirely from parallax ($Q_{\rm TC}=2.56$). For the stripped-star model, 14 control apertures contained a candidate and two yielded a match at least as good as TC. For the black-hole model, the corresponding counts were 15 and three. The resulting chance-coincidence frequencies are $2/1002$ ($2\times 10^{-3}$) and $3/1002$ ($2\times 10^{-3}$), respectively. The field stars that scored at least as well as TC in either model were $3.1$--$5.8$~mag fainter than TC in $G$ and lay $36.4$--$52.1$~arcsec from their aperture centres, compared with the much closer separation of $17.79$~arcsec between TC and \mwc. 

This test applies to a search around one target out to $10^5$~au with no magnitude cut. The surface-density estimate in Section~\ref{sec:field} applies to bright neighbours ($G\leq13$) within TC's observed separation.

\section{Upper limit on the photocentre orbit}\label{app:orbit}
We fixed the period, eccentricity and time of periastron to each spectroscopic solution (Section~\ref{sec:orbit}) and fitted the size and orientation of the photocentre orbit. The along-scan residuals showed more scatter than expected from the formal CCD uncertainties alone (reduced $\chi^2=1.86$). A systematic uncertainty of 0.096~mas was added in quadrature to each CCD, estimated by maximum likelihood in the six-parameter single-source fit and held fixed when fitting each spectroscopic ephemeris. For comparison, the DR4 epoch file gives an unscaled source excess noise of 0.074~mas. The catalogue value of 0.046~mas includes the DR4 magnitude- and colour-dependent rescaling \citep{Hernandez2026}. 

At $P=59.037$~d the fitted photocentre semi-major axis was
$26.7\,\mu$as. To estimate the uncertainty in the four orbital
coefficients, we used a wild cluster bootstrap with one group per
transit \citep{Cameron2008}. For each transit $g$, we formed the
vector $\boldsymbol r_g$ of residuals from the joint astrometric and
orbital fit, each divided by its adopted CCD uncertainty. We corrected
for the tendency of the fit to reduce its own residuals by applying
$\tilde{\boldsymbol r}_g=(I-H_{gg})^{-1/2}\boldsymbol r_g$, where
$H_{gg}$ is the transit's block of the weighted-fit projection matrix
\citep{Bell2002}. In each of the 19 999 trials, we independently chose for each of the 119 transits
whether to retain or flip the signs of all its leverage-corrected
CCD residuals, with equal probability.
We added the signed residuals to the fitted positions in
the same uncertainty units and refitted the model at fixed ephemeris
and weights. Applying the same sign to every CCD in a transit
preserves the pattern of residuals within that transit.

For the $2\times2$ matrix of fitted orbital coefficients, the 95th percentile of the largest singular value of the change from the original fit was $33.9\,\mu$as. This bounds the corresponding change in semi-major axis, giving a conservative upper limit of $(26.7+33.9)\,\mu{\rm as}=60.6\,\mu$as. The 95~per cent confidence level is approximate and assumes the adopted ephemeris and weights and independent transits with sign-symmetric errors. Grouping neighbouring transits less than a day apart into 52 visits gave $60.2\,\mu$as.

\section{A transit-based check on the parallax difference}
\label{app:transit_parallax}

Separately, we also checked the relative parallaxes of TC and \mwc\ using the epoch-level data ourselves. For both stars, we averaged the accepted along-scan CCD positions and the corresponding astrometric model coefficients within each field-of-view transit. We fitted a six-parameter single-source model to these transit means, giving each transit equal weight and fitting the pseudocolour term freely. We used all 119 transits of \mwc\ and all 109 of TC.

To estimate the uncertainty in the parallax difference, we matched transits whose mean observing times differed by less than 120~s. This identified 106 pairs, all separated by less than 5~s. We treated each matched pair as one unit and each of the 16 unmatched transits as a separate unit. In each of 5000 bootstrap realisations, we drew 122 such units with replacement and refitted both stars. Resampling each matched pair together preserves correlations between measurements made on the same visit. The standard deviation of the resulting parallax differences was $16\,\mu$as.

\newcommand{\pmunit}{\masyr}
\section{A possible extended association around MWC~656?}\label{app:extended_association}

\begin{table}
\centering
\caption{Candidate association members within 10~pc of \mwc, ordered by projected separation $R$. $\varpi_{\rm c}$ is the bias-corrected parallax with its formal $1\sigma$ uncertainty. $\Delta\mu$ is the magnitude of the proper-motion residual relative to the projected mean motion of \mwc\ and TC.}
\label{tab:association_candidates}
\begin{tabular}{@{}lrrcr@{}}
\toprule
DR4 source ID & $R$ & $G$ & $\varpi_{\rm c}$ & $\Delta\mu$\\
 & (pc) & (mag) & (mas) & ($\masyr$)\\
\midrule
1982362844330764800 & 1.45 & 16.93 & $0.523\pm0.040$ & 0.083\\
1982362844330764544 & 1.46 & 17.15 & $0.523\pm0.043$ & 0.012\\
1982360714027067776 & 3.99 & 15.72 & $0.534\pm0.020$ & 0.039\\
1982267839654903936 & 6.48 & 16.54 & $0.554\pm0.031$ & 0.026\\
1982315840208863616 & 8.05 & 16.51 & $0.571\pm0.029$ & 0.053\\
\bottomrule
\end{tabular}
\end{table}

\begin{figure}
\centering
\includegraphics[width=.82\columnwidth]{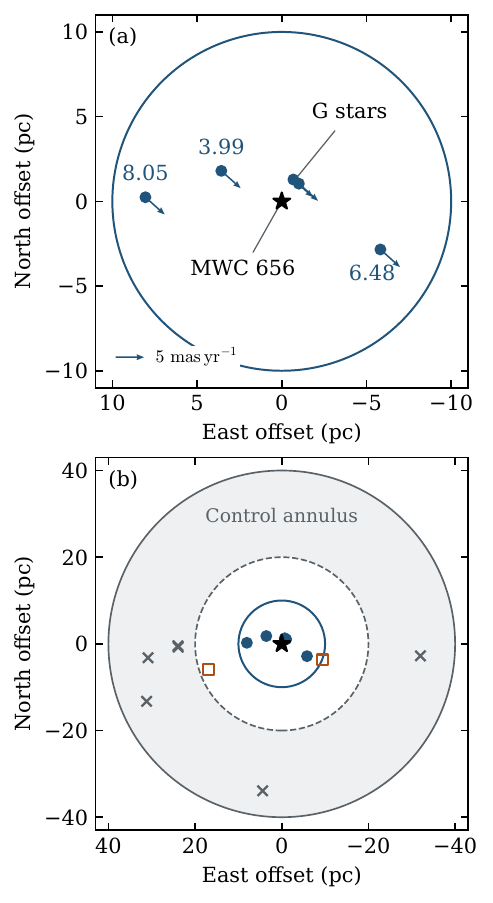}
\caption{\gaia\ DR4 search for co-moving stars around \mwc\ (star symbol). Offsets are projected distances at 1.9~kpc, with north up and east left. (a) Filled circles mark the five candidates within 10~pc. Arrows show their measured proper motions on the indicated scale. The three outer candidates are labelled by projected separation in pc (Table~\ref{tab:association_candidates}). (b) The same aperture in the wider field. Open squares mark the two additional matches at 10--20~pc. Crosses mark the six matches in the shaded 20--40~pc control annulus.}
\label{fig:association_field}
\end{figure}

As discussed in Section\,\ref{sec:field}, there is no known association in this direction at the distance of \mwc. In order to identify signs of any grouping that has been previously missed, we searched for co-moving stars within a projected radius of 10~pc ($18.1$~arcmin at 1.9~kpc) around \mwc. This scale was chosen based on the study of \citet{Kerr2025}, in which 15 nearby sparse young associations with mass estimates have a median three-dimensional half-mass radius of 12~pc. We selected \gaia\ DR4 sources with reliable astrometry, raw parallax signal-to-noise ratio $\geq5$ and bias-corrected parallax within $0.05$~mas of that of \mwc\ ($0.524$~mas; Table\,\ref{tab:astrometry}). To account for changing perspective across the field, we used the common distance to \mwc\ and TC and a systemic radial velocity ($-29.4$~\kms) in order to compute their averaged 3D space velocity and projected the result onto the sightline for each tested field star. We required the magnitude of the residual proper motion to be at most $0.10~\masyr$ ($0.90$~\kms\ at 1.9~kpc), excluding \mwc\ and TC and imposing no magnitude cut.

Five stars pass these cuts within 10~pc (Table~\ref{tab:association_candidates} and Fig.~\ref{fig:association_field}). The two nearest are classified as G-type in DR4\footnote{from the broad spectral types assigned by ESP-ELS from \gaia\ BP/RP spectra+photometry and published in the \texttt{ap\_xp} table; \citep{Fremat2026}.} and lie about 1.46~pc north-west of \mwc. The remaining spread out to $\approx$\,8~pc. 
As a control sample, we conduct the same search within a larger 20--40~pc annulus covering 12 times the solid angle. This finds six stars passing the same cuts; a uniform field at this density would yield 0.50 matches within 10~pc. The comparison of the central aperture and the control annulus suggests the presence of a central density enhancement, albeit with small-number statistics. 
Doubling the parallax tolerance retains the same five candidates and raises the expected count within 10~pc to 1.17.

If the outermost candidate in Fig.\,\ref{fig:association_field} shares the binary's origin, the population extends to at least 8~pc from \mwc\ in projection. Allowing $\pm10$~pc of depth in the proper-motion prediction would retain all five candidates; their individual parallax uncertainties exceed the $0.0028$~mas parallax change over 10~pc. The putative field associations are all 3.1--4.6\,mag fainter than TC, and none has a main-catalogue DR4 radial velocity.

\section{A search for wide companions to early-type Be stars}
\label{app:be_comparison}

We selected 130 B0--B3 Be stars from the KELT and TESS samples of \citet{Labadie-Bartz2017,Labadie-Bartz2022}, requiring a unique \gaia\ DR4 counterpart with reliable astrometry, a $G$ magnitude within 1.5~mag of that of \mwc\ and a bias-corrected parallax within a factor of 1.5 of its value. We searched each field to a projected separation of $10^5$~au. We required agreement in corrected parallax within five combined formal standard errors and applied the same tolerance to the proper-motion difference after allowing for orbital motion at an assumed total mass of $11.1\,\msun$ (Appendix~\ref{app:field}).

\begin{figure}
\centering
\includegraphics[width=0.85\columnwidth]{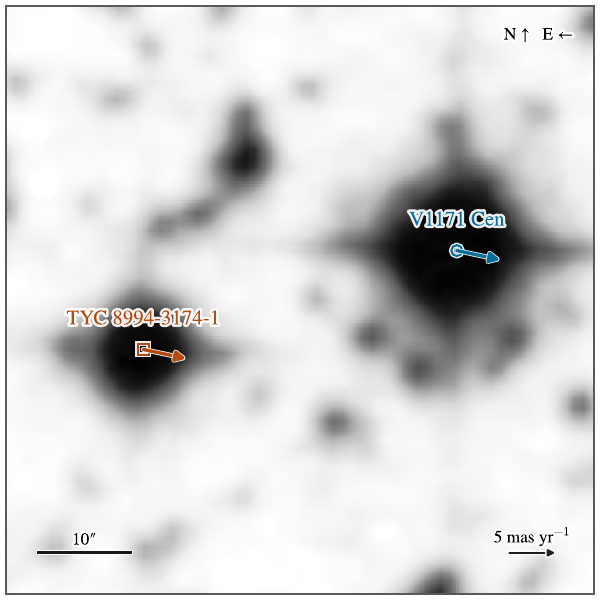}
\caption{V1171~Cen (circle) and its candidate wide companion TYC~8994-3174-1 (square) on the DSS2 red plate of 1993 June 20. North is up and east is left. The symbols mark the DR4 positions propagated to the plate epoch. Arrows show the DR4 proper motions on the scale indicated. The bar marks 10~arcsec.}
\label{fig:v1171}
\end{figure}

We found 43 candidate neighbours around 29 of the 130 Be stars (22~per cent). Repeating the search at 60 displaced positions per star yielded candidates in 1088 of 7800 control apertures (14~per cent). This indicates a mild excess of companions to Be stars, detailed study of which is left to future work. For our purpose here, we note that five candidates had astrometric scores at least as good as TC's and were at least as bright relative to their hosts ($\Delta G\leq3.88$~mag). But of these, only one, the neighbour of V1171~Cen (TYC~8994-3174-1; Fig.~\ref{fig:v1171}) lay within a factor of two of TC's projected separation.

None of the 12 Be stars with independent catalogue evidence for an inner binary companion had a wide candidate. Six had orbital solutions in \gaia\ DR4 or the Ninth Catalogue of Spectroscopic Binary Orbits \citep{Pourbaix2004}. SIMBAD lists the other six as high-mass X-ray binaries \citep{Wenger2000}. For this subset, zero detections in 12 trials give a one-sided 95~per cent binomial upper limit of 22~per cent on the fraction with a detectable wide candidate.

\label{lastpage}
\end{document}